\documentclass[aps, 10pt, prd, notitlepage,twocolumn, superscriptaddress, nofootinbib, tightenlines, floatfix]{revtex4-2}

\usepackage[linktocpage,breaklinks]{hyperref}
\usepackage[dvipsnames]{xcolor}
\usepackage{newtxtext}
\usepackage{newtxmath}
\usepackage[T1]{fontenc}
\usepackage{amsmath}
\usepackage{tensor}
\usepackage[utf8]{inputenc}
\usepackage{bm}

\usepackage{graphicx}
\definecolor{coolblack}{rgb}{0.0, 0.18, 0.39}
\definecolor{darkred}{rgb}{0.5,0,0}
\definecolor{darkgreen}{rgb}{0,0.5,0}
\definecolor{darkblue}{rgb}{0,0,0.5}
\definecolor{lapislazuli}{rgb}{0.15, 0.38, 0.61}
\definecolor{venetianred}{rgb}{0.78, 0.03, 0.08}
\definecolor{bleudefrance}{rgb}{0.19, 0.55, 0.91}
\definecolor{dogwoodrose}{rgb}{0.84, 0.09, 0.41}
\hypersetup{colorlinks=true, citecolor=darkred, linkcolor=darkred,
urlcolor = darkred}

\newif\ifshowtodo \showtodotrue

\newcommand{\nn}{\nonumber}

\begin{document}

\title{Mimicking a black hole too well destabilizes a gravastar}

\author{Caio F. B. Macedo}\email{caiomacedo@ufpa.br}
\affiliation{Faculdade de Física, Campus de Salin\'opolis, Universidade Federal do Par\'a, 68721-000, Salin\'opolis, Par\'a, Brazil}\affiliation{Programa de Pós-Graduação em Física, Universidade Federal do Para, 66075-110, Belém, PA, Brazil}

\author{Paolo Pani}\email{paolo.pani@uniroma1.it}
\affiliation{Dipartimento di Fisica, ``Sapienza'' Universit\`a di Roma \& Sezione INFN Roma1, P.A. Moro 5, 00185, Roma, Italy}

\begin{abstract}
The thin-shell gravastar is a widely used model of a horizonless black-hole mimicker. We revisit its polar perturbations and show that it is linearly unstable unless the stiffness parameter of the shell lies in a window that depends on the compactness of the star. When the shell is decoupled from the gravitational radiation, akin to the Cowling approximation, the shell oscillation frequency and the stability window can be written in closed form, and the full problem has a similar structure. Near the black-hole limit, stability requires the stiffness parameter to be $v_s^2\gtrsim M/[6(R-2M)]\gg1$, with $M$ being the star's mass and $R$ its radius. We confirm the instability through time-domain evolutions, reproducing the growth rates of the frequency domain computations.
\end{abstract}

\maketitle

\section{Introduction}
Gravitational-wave observations increasingly test whether the dark compact objects in the Universe are Kerr black holes (BHs)~\cite{Cardoso:2019rvt,Maggio:2021ans,LIGOScientific:2026wpt}. Among the horizonless alternatives, gravitational-vacuum condensate stars (gravastars)~\cite{Mazur:2001fv,Mazur:2004fk,Mottola:2023jxl} are among the best studied. In their simplest version~\cite{Visser:2003ge}, a de~Sitter core is matched to a Schwarzschild exterior of mass $M$ through an infinitesimally thin shell of radius $R$, which can approach the BH limit $R\to2M$. This thin-shell model has been used to compute quasinormal modes (QNMs)~\cite{Pani:2009ss,Pani:2010em}, electromagnetic imaging~\cite{Sakai:2014pga,Rosa:2024bqv}, tidal deformabilities and multipole moments~\cite{Pani:2015tga,Uchikata:2016qku}, and the echoes and signals expected from ultracompact objects~\cite{Cardoso:2016rao,Cardoso:2019rvt}. 

However, the model is viable only if it is dynamically stable, or at least if any instability develops on timescales much longer than those of astrophysical interest. Some equations of state of the shell make it stable against radial perturbations~\cite{Visser:2003ge,Carter:2005pi}. For nonradial perturbations, Pani {\it et al.}~\cite{Pani:2009ss} considered the model with vanishing surface energy density and a shell whose pressure and density perturbations are related by $\delta p=v_s^2\,\delta\Sigma$, with $v_s$ being a constant that encodes the stiffness of the star. For exotic shell matter $v_s$ need not be a sound speed~\cite{Poisson:1995sv}. In Ref.~\cite{Pani:2009ss} it was found that the real and imaginary parts of the frequency of weakly damped polar modes vanish together along a critical curve in the plane of compactness $M/R$ and $v_s$. Beyond this curve these modes could not be found, and Ref.~\cite{Pani:2009ss} conjectured that they disappear without leaving an instability. It also reported an instability of a different kind, for $v_s^2\gtrsim0.84$ and low compactness.

Two recent results put this model in a new light. Yang, Bonga and Pan showed that self-gravitating membranes whose surface pressure and surface density have the same sign are unstable to warping at large multipole order $l$~\cite{Yang:2022gic}. Pitre, Schneider and Poisson extended this to all $l\geq2$ for thin perfect-fluid shells with a Minkowski interior and positive surface density, for all compactnesses and adiabatic indices they considered~\cite{Pitre:2026msx}. They argued that the interior is immaterial, and suggested that unstable modes should have been present in the gravastar model of Ref.~\cite{Pani:2009ss}. However, that model has vanishing surface density. The criterion of Ref.~\cite{Yang:2022gic}, which involves the ratio of surface pressure to surface density, does not apply to it directly, and Ref.~\cite{Pitre:2026msx} does not cover it. In this paper we add to the discussion by further investigating the thin-shell gravastar stability against polar perturbations. Near the BH limit it is unstable for any shell with $v_s^2=\mathcal{O}(1)$, as anticipated in Ref.~\cite{Pitre:2026msx}: the weakly damped mode of Ref.~\cite{Pani:2009ss} does not disappear at the critical curve but becomes a purely growing mode. Unlike the shells of Refs.~\cite{Yang:2022gic,Pitre:2026msx}, however, the gravastar has a stability window, which we determine in \textit{closed form} for the decoupled shell and numerically for the coupled problem. We use $G=c=1$.

\section{Model and perturbations}
We consider thin-shell gravastars described by the background metric~\cite{Visser:2003ge,Pani:2009ss}
\begin{equation}
ds^2=-f\,dt^2+\frac{dr^2}{f}+r^2d\Omega^2,\ \ f=\begin{cases}1-\frac{2Mr^2}{R^3}, & r<R,\\[2pt] 1-\frac{2M}{r}, & r>R,\end{cases}\label{eq:metric}
\end{equation}
where $d\Omega^2$ is the metric of the unit sphere, $M$ is the mass, $R$ is the radius of the shell, and the time coordinate $t$ is continuous across the shell. Israel's conditions~\cite{Israel:1966rt} give a shell with surface energy density $\Sigma=0$ and surface pressure $p=3M/[8\pi R^2\sqrt{f(R)}]$, which diverges as $R\to2M$.  Following Ref.~\cite{Pani:2009ss}, we model the shell as a perfect fluid whose perturbations obey $\delta p=v_s^2\,\delta\Sigma$, with $v_s^2=dp/d\Sigma$ at the background. The background fixes $p$ but not $v_s^2$, which depends on the unknown microphysics of the shell and which we treat as a parameter.

We consider polar perturbations of multipole index $l\geq2$ with time dependence $e^{-i\omega t}$, described on each side of the shell by the Zerilli function $\Psi(r)$~\cite{Pani:2009ss}, which satisfies
\begin{equation}
\frac{d^2}{dr_*^2}\Psi(r)+[\omega^2-V(r)]\Psi(r)=0,
\label{eq:mastereq}
\end{equation}
where $r_*$ is the tortoise coordinate, defined by $dr_*/dr=1/f$. The effective potential is given by
\begin{align}
V(r)&=\frac{2   f }{r^3 (3 M+\Lambda  r)^2}\bigg[9 M^2 r (f+\Lambda -1)\nonumber\\
&+27 M^3+3 \Lambda ^2 M r^2+\Lambda ^2 (\Lambda +1) r^3\bigg],
\end{align}
with $\Lambda\equiv \frac{1}{2}(l+2)(l-1).$

The perturbed junction conditions, i.e., continuity of the induced metric and Israel's conditions at first order, coincide with those presented in Ref.~\cite{Pani:2009ss}. In terms of $\Psi$ they become a transfer matrix between the inner ($R^-$) and outer ($R^+$) faces of the shell (see Appendix~\ref{app:junction}),
\begin{equation}
\begin{pmatrix}\Psi\\ d\Psi/dr_*\end{pmatrix}_{R^+}=\mathbf{T}(\omega)\begin{pmatrix}\Psi\\ d\Psi/dr_*\end{pmatrix}_{R^-},\label{eq:T}
\end{equation}
with $\det\mathbf{T}=1$. The entries of $\mathbf{T}$ are rational functions of $\omega^2$ whose only poles are the zeros of
\begin{align}
D(\omega)&=R^3\left[2\Lambda R+2M-4v_s^2(R-2M)\right]\omega^2\nonumber\\
&+l(l+1)\left[2M^2-v_s^2(R-2M)(2\Lambda R+4M)\right].\label{eq:D}
\end{align}
At fixed $\omega$ and $v_s$, $\mathbf{T}=\mathbf{1}+\mathcal{O}(R-2M)$, where $\mathbf{1}$ is the identity. This limit is not uniform near the zeros of $D$, and these zeros control the stability.

\subsection{Decoupled shell}
As shown in Appendix~\ref{app:junction}, the zeros of $D$ are the oscillation frequencies of the shell when its coupling to the radiation is neglected. This is the analogue of the Cowling approximation for the fluid modes of stars, in which the metric perturbations are neglected~\cite{Cowling:1941nqk}. Using $D(\omega_s)=0$, we obtain
\begin{equation}
\omega_s^2=\frac{l(l+1)\left[v_s^2(R-2M)(2\Lambda R+4M)-2M^2\right]}{R^3\left[2\Lambda R+2M-4v_s^2(R-2M)\right]}\,.\label{eq:ws}
\end{equation}
For $R\to2M$ at fixed $v_s$,
\begin{equation}
M^2\omega_s^2\to-\frac{l(l+1)}{8[l(l+1)-1]}\,,\label{eq:limit}
\end{equation}
i.e., $-3/20$ for $l=2$ and $-1/8$ for $l\to\infty$. Near the BH limit the decoupled shell is therefore unstable for any $v_s^2=\mathcal{O}(1)$: it has a mode $\omega=i\sigma$ with a strong growth rate $0.35\lesssim\sigma M\lesssim0.39$. The reason is visible in Eq.~\eqref{eq:ws}: the stabilizing contribution of the shell's stiffness is suppressed by the redshift factor $R-2M$, whereas the destabilizing term $-2M^2$ is not. The shell is stable when the numerator and denominator of Eq.~\eqref{eq:ws} are both positive (they cannot be both negative), i.e., when
\begin{equation}
\frac{2M}{2\Lambda R+4M}<\kappa<\frac{2\Lambda R+2M}{4M}\,,\qquad\kappa\equiv\frac{v_s^2(R-2M)}{M}\,.\label{eq:window}
\end{equation}
Both bounds are most restrictive for $l=2$, for which the window becomes $1/6<\kappa<5/2$ as $R\to2M$. Ultracompact thin-shell gravastars therefore need $v_s^2\sim M/(R-2M)\gg1$. At fixed $R$ and $v_s$, the lower bound is violated for $(l-1)(l+2)<2M/(\kappa R)-4M/R$, so the number of unstable multipoles grows as $R\to2M$. As an example, for $R=2.0001M$ and $v_s^2=1$, the decoupled shell is unstable for all multipoles up to $l\approx100$. Above the window the denominator of Eq.~\eqref{eq:ws} is negative, and the shell is unstable again. In the following we call fluid mode the mode of the coupled problem that reduces to Eq.~\eqref{eq:ws} when the coupling is neglected.

\begin{figure}[tb]
\includegraphics[width=\columnwidth]{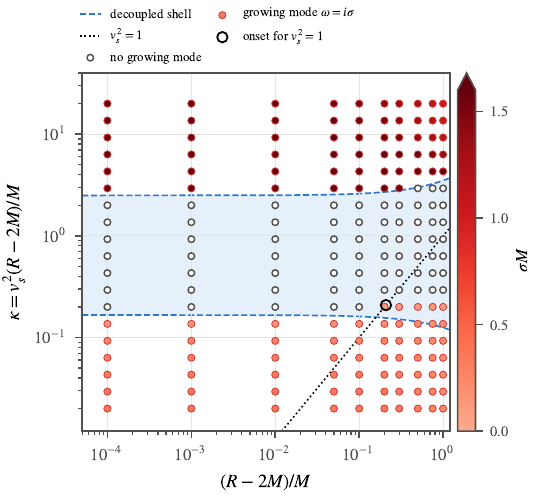}
\caption{Stability of the thin-shell gravastar against quadrupolar polar perturbations. Filled circles: growing mode $\omega=i\sigma$ (color: $\sigma M$, saturated above $1.6$). Open circles: no growing mode on the imaginary axis. Dashed lines and shading: window~\eqref{eq:window} of the decoupled shell. Dotted line: $v_s^2=1$; the open black circle marks the onset of stability along it, $R_c=2.2085M$.}
\label{fig:map}
\end{figure}

\subsection{Coupled problem}
The modes are the zeros of the Wronskian $W(\omega)$ between the solution regular at the center, continued through the shell with Eq.~\eqref{eq:T}, and the solution that is purely outgoing at infinity, $\Psi\sim e^{i\omega r_*}$. Unstable modes have ${\rm Im}\,\omega>0$. The poles of $\mathbf{T}$ are removed by working with $W(\omega)D(\omega)$. For ${\rm Im}\,\omega>0$ the outgoing solution decays at infinity. We integrate the regular solution outward along the real $r$ axis, using the junction conditions at the surface, to a radius where the asymptotic series of the outgoing solution is accurate, and evaluate $W$ there. On the positive imaginary axis $WD$ is real, up to a constant factor. We locate growing modes $\omega=i\sigma$ from its sign changes on a grid $4\times10^{-3}\leq\sigma M\leq8$ and polish them with Brent's method. Near $R=2M$ the grid must be refined around the zeros of $D$, because the growing mode lies within $\mathcal{O}(R-2M)$ of them and can be easily missed. We verified that the growing modes are insensitive to the numerical parameters of the integration.

\begin{figure}[tb]
\includegraphics[width=\columnwidth]{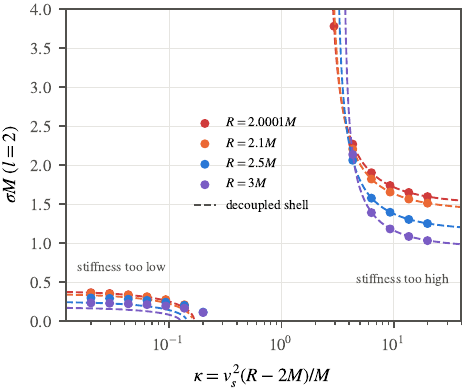}
\caption{Growth rate of the unstable quadrupolar mode as a function of $\kappa$ for four radii (circles), compared with the decoupled shell, $\sigma=\sqrt{-\omega_s^2}$ from Eq.~\eqref{eq:ws} (dashed). Between the two branches we find no growing mode.}
\label{fig:sigma}
\end{figure}

\begin{table}[tb]
\caption{Polar modes of the thin-shell gravastar. Columns 2--4: growth rate $\sigma M$ of the mode $\omega=i\sigma$ for $R=2.0001M$, with $v_s^2=0$ and $v_s^2=1$, and the decoupled limit $R\to2M$, Eq.~\eqref{eq:limit}. Column 5: critical value $v_{s,c}^2$ for $R=2.5M$, the fiducial case explored in Ref.~\cite{Pani:2009ss}, below which a growing mode exists. Column 6: frequency $\omega M$ of the fluid mode for $R=2.0001M$ and $\kappa=1$ ($v_s^2=10^4$), for which we find no growing mode. }
\begin{ruledtabular}
\setlength{\tabcolsep}{2pt}\footnotesize
\begin{tabular}{cccccc}
$l$ & $v_s^2=0$ & $v_s^2=1$ & Eq.~\eqref{eq:limit} & $v_{s,c}^2$ & $\kappa=1$\\
\hline
$2$ & $0.38730$ & $0.38719$ & $0.38730$ & $0.4603$ & $1.11794-1.4\times10^{-5}i$\\
$3$ & $0.36933$ & $0.36911$ & $0.36927$ & $0.2886$ & $1.35389-1.1\times10^{-6}i$\\
$4$ & $0.36287$ & $0.36251$ & $0.36274$ & $0.2074$ & $1.67144-2.2\times10^{-6}i$\\
$5$ & $0.35982$ & $0.35928$ & $0.35960$ & $0.1609$ & $2.00679-8.6\times10^{-6}i$\\
\end{tabular}
\end{ruledtabular}
\label{tab:modes}
\end{table}

\section{Results}

Figure~\ref{fig:map} shows the stability map for $l=2$ on a grid of $10$ radii, $2.0001\leq R/M\leq3$, and $19$ values of $\kappa$, $0.02\leq\kappa\leq20$. The coupled problem has a structure similar to that of Eq.~\eqref{eq:window}. The quadrupole is unstable below a lower boundary that agrees with the decoupled one near $R=2M$, within the resolution of the grid, and lies slightly above it for less compact stars. It is also unstable above an upper boundary at $\kappa=\mathcal{O}(1)$. Figure~\ref{fig:sigma} shows that near $R=2M$ the coupling to the radiation hardly changes the growth rate: the coupled mode lies within $\mathcal{O}(R-2M)$ of the decoupled one. For $R=2.0001M$ and $v_s^2=1$ we find $\sigma M=0.38719$, a growth time of $2.6M$, i.e., about $13\,$s for $M=10^6M_\odot$ and $0.1\,$ms for $M=10M_\odot$. All multipoles $l=2,\dots,5$ are unstable at a comparable rate (Table~\ref{tab:modes}). Along $v_s^2=1$, stability against quadrupolar perturbations sets in at $R_c=2.2085M$, i.e., for compactness $M/R\lesssim0.453$. For $R=2.5M$, the fiducial compactness of Ref.~\cite{Pani:2009ss}, the real and imaginary parts of the quadrupolar fluid-mode frequency vanish as $v_s^2$ decreases to $v_{s,c}^2=0.4603$, and below this value the mode is purely imaginary and growing. This is the behavior of the weakly damped modes of Ref.~\cite{Pani:2009ss} at their critical curve, with which we identify the lower boundary of Fig.~\ref{fig:map}. The critical values decrease with $l$ (Table~\ref{tab:modes}), so the quadrupole sets the stability bound. We have checked that our stability threshold and the numerical modes are in good agreement with those presented in Ref.~\cite{Pani:2009ss}.

Inside the window we find no growing modes. For $R=2.0001M$ with $\kappa=1$ (for $l=2,\dots,5$) and with $\kappa=0.5$ and $2$ (for $l=2$), and for $R=2.5M$ with $v_s^2=0.6$, $0.8$ and $1$ (for $l=2,\dots,5$), we also searched off the imaginary axis, by counting with Cauchy's argument principle the zeros of $WD$ inside the rectangle $|{\rm Re}\,\omega M|\leq3$, $2\times10^{-3}\leq{\rm Im}\,\omega M\leq3$. Since $W$ has a pole of order $l$ at $\omega=0$, just below the contour, we apply the argument principle to $\omega^lWD$, which is regular there. The winding number vanishes to within $3\times10^{-12}$, i.e., there is no growing mode in this region. The fluid mode of these shells is long-lived. For $R=2.0001M$ and $\kappa=1$ its damping time $1/|{\rm Im}\,\omega|$ exceeds $7\times10^4M$ for $l=2,\dots,5$ (Table~\ref{tab:modes}).

\subsection{Time-domain check}
Every entry of $\mathbf{T}$ has the form $a_{ij}+b_{ij}/D(\omega)$, with real constants $a_{ij}$ and $b_{ij}$ that depend on $R$, $l$ and $v_s$. The matrix $\mathbf{b}$ has rank one, as $\det\mathbf{T}=1$ requires, so we write $\mathbf{b}=\mathbf{u}\,\boldsymbol{\beta}^{T}$ with two constant vectors $\mathbf{u}$ and $\boldsymbol{\beta}$. The junction~\eqref{eq:T} can then be written in the time domain with a single shell variable $q(t)$, which for $\boldsymbol{\beta}=(1,2R/[l(l+1)])^{T}$ is proportional to the perturbation of the surface energy density, that is
\begin{equation}
    \delta\Sigma=-\frac{3[l(l+1)]^2(l-1)(l+2)M\sqrt{R(R-2M)}}{32\pi R^2}\,q.
\end{equation}
We have
\begin{equation}
d_2\ddot q-d_0q=-\boldsymbol{\beta}^{T}\mathbf{v}_-,\qquad\mathbf{v}_+=\mathbf{a}\,\mathbf{v}_-+\mathbf{u}\,q,\label{eq:td}
\end{equation}
where a dot denotes $d/dt$, $\mathbf{v}_\pm=(\Psi,\partial_{r_*}\Psi)^{T}$ at $R^\pm$, and $d_2$ and $d_0$ are the coefficients of Eq.~\eqref{eq:D}, $D=d_2\omega^2+d_0$. Eliminating $q$ for the time dependence $e^{-i\omega t}$ gives back Eq.~\eqref{eq:T}. For the decoupled shell ($\mathbf{u}\to0$), $q$ grows as $e^{\sqrt{d_0/d_2}\,t}$ when $\omega_s^2=-d_0/d_2<0$. We evolve the Zerilli equation on each side of the shell with second-order finite differences in the tortoise coordinate and fourth-order Runge--Kutta time stepping. We impose Eq.~\eqref{eq:td} at the shell, regularity at the center and an outgoing condition far from the star. The initial data are a time-symmetric Gaussian pulse of width $M$ centered at $r_*=-8M$, between the shell ($r_*=-17.8M$ for $R=2.0001M$) and the light ring at $r=3M$, with $q=\dot q=0$.

\begin{figure}[tb]
\includegraphics[width=\columnwidth]{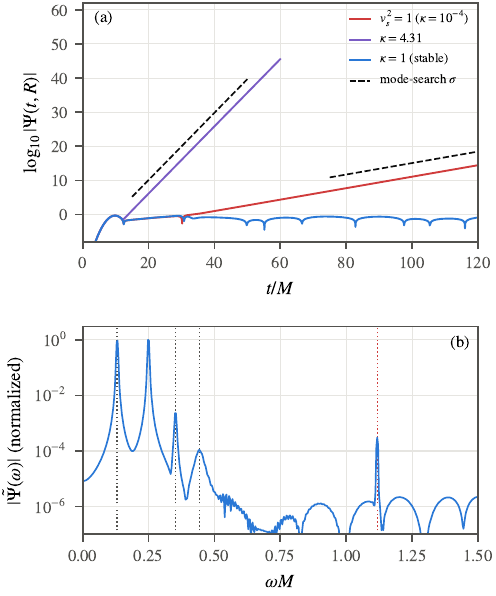}
\caption{Time evolution of quadrupolar perturbations for $R=2.0001M$. (a) Zerilli function at the outer face of the shell for $v_s^2=1$ ($\kappa=10^{-4}$) and $\kappa=4.31$, which are unstable, and for $\kappa=1$, which shows no growth. Dashed lines: slope given by the growth rate of the mode search, shifted upward for visibility. (b) Spectrum of the stable evolution ($\kappa=1$, $100M\leq t\leq2000M$, Hann window). Dotted lines: ${\rm Re}\,\omega$ of the trapped modes and of the first mode above the barrier (gray) and of the fluid mode (red) from the mode search.}
\label{fig:td}
\end{figure}

Figure~\ref{fig:td} shows the results for $R=2.0001M$ and $l=2$. For $v_s^2=1$ the signal grows exponentially, at a rate $\sigma M=0.3871905$, and we verify this number using grid spacings $\Delta r_*=0.04$, $0.02$ and $0.01M$. This agrees with the mode search to all quoted digits, and it differs from the decoupled value $\sqrt{d_0/d_2}\,M=0.387153$, so the evolution resolves the coupling to the radiation. On the upper branch ($\kappa=4.31$) and near the lower boundary ($\kappa=0.093$) we find $\sigma M=2.2698126$ and $0.2627583$, again identical to the mode search. For the stiff shell with $\kappa=1$ the signal does not grow over $2000M$. Its spectrum [Fig.~\ref{fig:td}(b)] shows peaks at $\omega M=0.1309$, $0.2496$, $0.3521$ and $1.1180$. The first three are the long-lived modes trapped between the center and the light-ring barrier, for which the mode search gives ${\rm Re}\,\omega M=0.1310$, $0.2495$ and $0.3521$, and the last is the fluid mode of Table~\ref{tab:modes}. The broad peak at $\omega M\approx0.44$ is a short-lived mode above the barrier, $\omega M=0.4433-0.0187i$. All agree to within the frequency resolution, $\Delta\omega=0.003/M$. Generic initial data excite all modes, so the late-time growth rate is that of the fastest-growing mode. The evolutions therefore confirm that the purely imaginary mode is the dominant instability. They use the same junction conditions as the mode search, so they test the mode search and the absence of other growing modes, not the junction conditions themselves. The latter follow from the perturbed Israel conditions and agree with Ref.~\cite{Pani:2009ss}.

\section{Discussion}
The instability found here is a property of the shell. It is already present when the shell is decoupled from the radiation, and near the BH limit the coupling shifts the growth rate only by $\mathcal{O}(R-2M)$. This is in line with the expectation of Ref.~\cite{Pitre:2026msx} that the interior is immaterial and that the model of Ref.~\cite{Pani:2009ss} has unstable modes. Two features distinguish the thin-shell gravastar with $\Sigma=0$ from the shells studied in Refs.~\cite{Yang:2022gic,Pitre:2026msx}. First, the instability is not present at all angular scales. At fixed $R$ and $v_s$ the unstable multipoles of the decoupled shell are bounded, $l\lesssim[2M/(\kappa R)]^{1/2}$, and at large $l$ the decoupled frequency~\eqref{eq:ws} is real, $\omega_s^2\simeq v_s^2f(R)\,l^2/R^2$. Second, the gravastar has a stability window. For $\kappa$ within a window close to Eq.~\eqref{eq:window} we find no growing mode, whereas the positive-density shells of Ref.~\cite{Pitre:2026msx} are unstable for all adiabatic indices considered. Reference~\cite{Pitre:2026msx} also noted that in Newtonian theory a negative tidal constant requires a mode with $\omega^2<0$, and suggested that a similar connection may hold in general relativity. The negative tidal Love number of the thin-shell gravastar found in Refs.~\cite{Pani:2015tga,Uchikata:2016qku} fits this picture.

For ultracompact configurations, the stability window requires $v_s^2\sim M/(R-2M)$, i.e., $1.7\times10^3\lesssim v_s^2\lesssim2.5\times10^4$ for $R=2.0001M$. This is not excluded for exotic shell matter, whose $v_s^2$ need not be a propagation speed~\cite{Poisson:1995sv} and whose background pressure diverges as $R\to2M$. It does mean, however, that ultracompact thin-shell gravastars with $v_s^2\leq1$, which underlie much of the phenomenology of gravastar QNMs, tidal deformability and echoes~\cite{Pani:2009ss,Pani:2015tga,Uchikata:2016qku,Cardoso:2016rao,Cardoso:2019rvt}, are linearly unstable on a dynamical timescale. The instability is much faster than the nonlinear instability associated with long-lived modes trapped by the stable light ring~\cite{Keir:2014oka,Cardoso:2014sna}. Stiff, stable shells raise a different issue. Their fluid mode is long-lived and couples strongly to matter crossing the shell. A test particle of mass $\mu$ that falls radially through a gravastar with $R=2.0001M$ and $\kappa=1$, with Lorentz factor $1.001$ at infinity, radiates $\sim10^5\mu^2/M$ through the quadrupolar fluid mode. This exceeds its kinetic energy at infinity, $10^{-3}\mu$, unless $\mu/M\lesssim10^{-8}$~\cite{Macedo:inprep}.

Our analysis is restricted to polar perturbations of a thin shell in the model with $\Sigma=0$. Axial perturbations do not involve $v_s$~\cite{Pani:2009ss}, and we did not study them. The stability map relies on a search along the imaginary axis for $l=2$, and the argument principle, which we applied to the configurations listed above, does not exclude other growing modes outside the rectangle. For $R=2.0001M$, $l=2$ and $\kappa=1$, however, the time evolution shows no growth over $2000M$. We did not address the instability reported in Ref.~\cite{Pani:2009ss} for $v_s^2\gtrsim0.84$ and low compactness, which is not purely growing. Thin-shell gravastars with $\Sigma\neq0$ are not covered by our analysis; the results of Refs.~\cite{Yang:2022gic,Pitre:2026msx} suggest that those with $\Sigma>0$ are unstable. Whether gravastars with a shell of finite thickness~\cite{Mazur:2001fv,Cattoen:2005he,Chirenti:2007mk} or continuous profiles~\cite{Mottola:2023jxl,Jampolski:2023xwp} share the instability, and whether nonlinear evolution saturates it, are open questions.

\begin{acknowledgments}
We acknowledge financial support from the MUR FIS2 Advanced Grant ET-NOW (CUP:~B53C25001080001) and from the INFN TEONGRAV initiative. This project was made possible through the support of Grant 63845 from the John Templeton Foundation. The opinions expressed in this publication are those of the authors and do not necessarily reflect the views of the John Templeton Foundation.
C.F.B.M. acknowledges Coordenação de Aperfeiçoamento de Pessoal de Nível Superior–Brasil (CAPES)–Finance Code 001, Fundação Amazônia de Amparo a Estudos e Pesquisa (FAPESPA), and Conselho Nacional de Desenvolvimento Científico e Tecnológico (CNPq). \\
\emph{Use of AI tools.} This work made use of the large language model
Claude Opus 5.5 (Anthropic).
Under the authors' direction, the tool was used to cross-check the perturbation equations, matching conditions, mode computations and time-evolution. The authors take full responsibility for the content.
\end{acknowledgments}

\appendix

\section{Perturbed junction conditions}\label{app:junction}

We consider the model for which $f$ is continuous at $r=R$ while $f'$ jumps from $f'_-=-4M/R^2$ to $f'_+=2M/R^2$. We denote by $[[X]]\equiv X(R^+)-X(R^-)$ the jump of a quantity across the shell. The polar metric perturbation in the Regge--Wheeler gauge reads
\begin{equation}
h_{ab}=
\left(
\begin{array}{c c c c}
f\,H_0 & i \omega H_1     & 0          & 0\\
*            & H_2/f & 0          & 0\\
*            & *                 & r^2 K & 0\\
*            &        *           &            & r^2\sin^2\theta K
\end{array}
\right)Y_{lm} (\theta,\phi)e^{-i\omega t},
\label{eq:metrip}
\end{equation}
with $(H_0,H_1,H_2,K)$ being functions of the radial coordinate only. The perturbed shell is located at $r=R+\xi_\pm Y_{lm}e^{-i\omega t}$ in the coordinates of the two sides. On each side we perform the gauge transformation generated by $\zeta^a_\pm=(\eta_\pm,\xi_\pm,G_\pm\partial_\theta,0)\,Y_{lm}e^{-i\omega t}$, after which the shell is at $r=R$ and $(t,\theta,\phi)$ are intrinsic coordinates on it. For the surface $r=R$ the unit normal is $n_a=\delta_a^r/\sqrt{g^{rr}}$, and to first order the extrinsic curvature is
\begin{align}
K_{ij}&=\frac{\sqrt{f}}{2}\,\partial_r g^{(0)}_{ij}-\frac{f^{3/2}}{4}h_{rr}\,\partial_r g^{(0)}_{ij}\nonumber\\
&-\frac{\sqrt{f}}{2}\left(\partial_ih_{rj}+\partial_jh_{ri}-\partial_rh_{ij}\right),
\end{align}
where $i,j\in\{t,\theta,\phi\}$ and $h_{ab}$ is the gauge-transformed perturbation. The shell is a perfect fluid, $S_{ij}=(\Sigma+p)u_iu_j+p\gamma_{ij}$. Israel's conditions, $[[K_{ij}]]-\gamma_{ij}[[K^k{}_k]]=-8\pi S_{ij}$, give in the background $\Sigma=0$ and $p=[[f']]/(16\pi\sqrt{f})=3M/(8\pi R^2\sqrt{1-2M/R})$. The perturbations of the shell are $\delta\Sigma$, $\delta p=v_s^2\,\delta\Sigma$, and the tangential velocity $\delta u^\theta=U\,\partial_\theta Y_{lm}e^{-i\omega t}/R^2$. The normalization of $u^i$ fixes $\delta u^t$.

Continuity of the induced metric $\gamma_{ij}$ gives four conditions. The $(t\theta)$ and traceless angular components give $[[\eta]]=[[G]]=0$, and we set $\eta_\pm=G_\pm=0$ by a choice of intrinsic coordinates. The angular trace gives $R[[K]]+2[[\xi]]=0$, and the $(tt)$ component gives $f[[H]]=[[f'\xi]]$, where $H\equiv H_0=H_2$. The perturbed Israel conditions give four more. The traceless angular part requires $[[\xi]]=0$, hence $[[K]]=0$, and the common displacement of the shell is
\begin{equation}
\xi=\frac{f(R)[[H]]}{[[f']]}\,.
\end{equation}
The $(t\theta)$ component fixes the tangential velocity, $U=-i\omega\sqrt{f(R)}\,[[H_1]]/[[f']]$. The $(tt)$ component gives $[[K']]=-8\pi\delta\Sigma/\sqrt{f(R)}$, and the angular trace gives Eq.~\eqref{eq:junctionPani} below. Collecting everything we have
\begin{align}
&[[K]]=0\,,\qquad [[K']]=-\frac{8\pi\,\delta\Sigma}{\sqrt{f(R)}}\,,\label{eq:junctionK}\\
&\frac{2M}{R^2}[[H]]-[[Hf']]-2f(R)[[H']]+4\omega^2[[H_1]]\nn\\
&\qquad=16\pi\sqrt{f(R)}(1+2v_s^2)\,\delta\Sigma\,.\label{eq:junctionPani}
\end{align}
The result agrees with the ones of Ref.~\cite{Pani:2009ss}.

To express these conditions in terms of the Zerilli function, we use the first-order Einstein equations and the following relations with the Zerilli function
\begin{align}
K&=	\frac{(3 M (-f+\Lambda +1)+\Lambda  (\Lambda +1) r)}{r (3 M+\Lambda  r)}\Psi+\frac{d\Psi}{dr_*},\label{eq:K}\\
H_1&= \frac{ \left(3 M r (f+\Lambda -1)+9 M^2-\Lambda  r^2\right)}{f r (3 M+\Lambda  r)}\Psi-\frac{r }{f}\frac{d\Psi}{dr_*}.\label{eq:H1}
\end{align}
Solving $[[K]]=0$ and the combination of Eqs.~(\ref{eq:junctionK})--(\ref{eq:junctionPani}) that eliminates $\delta\Sigma$ for $\Psi(R^+)$ and $d\Psi/dr_*(R^+)$ gives Eq.~\eqref{eq:T}. All entries of $\mathbf{T}$ share the denominator $(2\Lambda R+6M)\,D(\omega)$, with
$D(\omega)$ being given by Eq.~\eqref{eq:D}.
For example,
\begin{equation}
(\mathbf{T})_{12}=-\frac{6MR^2f(R)\left[2\Lambda R+2M-4v_s^2(R-2M)\right]}{(2\Lambda R+6M)\,D(\omega)}\,.
\end{equation}
The remaining entries are lengthy. We verified that $\det\mathbf{T}=1$ identically. All entries of $\mathbf{T}-\mathbf{1}$ vanish as $R\to2M$.

The poles of $\mathbf{T}$ have a simple interpretation. Eliminating $\xi$, $U$ and the field on the outer face from the junction conditions leaves an equation of motion for the shell, driven by the Zerilli function on its inner face,
\begin{align}
D(\omega)\,\delta\Sigma=&-\frac{3l(l+1)\Lambda\,M\sqrt{R(R-2M)}}{16\pi R^2}\nn\times\\
&\left[l(l+1)\Psi+2R\frac{d\Psi}{dr_*}\right]_{R^-}.\label{eq:shelleom}
\end{align}
Considering $\omega^2\to-\partial_t^2$, this is a harmonic oscillator of frequency $\omega_s$ [given by Eq.~\eqref{eq:ws}] driven by the gravitational perturbation at the shell. If the gravitational perturbation at the shell is neglected, the right-hand side of Eq.~\eqref{eq:shelleom} vanishes, and the shell can oscillate only if $D(\omega)=0$, i.e., $\omega^2=\omega_s^2$. These are the modes of the shell decoupled from gravity, as in the Cowling approximation.

\bibliography{refs}

\end{document}